\documentclass[12pt,aps,onecolumn,pra,superscriptaddress,nofootinbib,floats,notitlepage,preprintnumbers]{revtex4-1}
\usepackage{amsmath,amssymb,color,mathrsfs, graphicx,verbatim,epsfig, bbm, wasysym,simplewick}
\usepackage[hyperfootnotes=false]{hyperref}
\usepackage{slashed}
\usepackage{fbb}
\allowdisplaybreaks

\newcommand{\beq}{\begin{equation}}
\newcommand{\eeq}{\end{equation}}
\newcommand{\beqa}{\begin{eqnarray}}
\newcommand{\eeqa}{\end{eqnarray}}
\newcommand{\mo}{\mathcal{O}}

\begin{document}

\title{The Sawtooth Renormalization Group}

\author{Matthew Baumgart}
\email{matt.baumgart@asu.edu}
\affiliation{Department of Physics, Arizona State University, Tempe, AZ 85287, USA}
\affiliation{Yukawa Institute for Theoretical Physics, Kyoto University, Kyoto 606-8502, Japan}

\begin{abstract}

The exact renormalization group provides conceptual clarity to the superficially problematic formalism of renormalizing quantum fields.  However, it is unwieldy to use in practice.  In his celebrated paper, Polchinski showed that trajectories in coupling space generically induce nonzero couplings for arbitrarily irrelevant operators.  By contrast, practical continuum RG only keeps marginal and relevant couplings nonzero, up to power-suppressed corrections, which can be systematically included.  We present here a novel, effective field theory-inspired derivation showing how the standard approach arises from the exact one.  Making use of a ``sawtooth'' that combines infinitesimal running in the Polchinski RG with matching calculations to zero out irrelevant couplings, we recover the usual Gell-Mann--Low $\beta$-function in $\phi^4$ theory with the irrelevant couplings set to zero, just as in practical calculations.  

\end{abstract}

\maketitle

\section{Introduction}

The working quantum field theorist has long felt a tension between the conceptual clarity of the Wilsonian renormalization group (RG), which demonstrates long-distance insensitivity to short-distance cutoffs, and the practical efficiency of continuum RG, tracking just a handful of physical parameters while blithely integrating up to infinity.  In Wilsonian RG, one follows the action of a theory as its high-momentum modes are integrated out (see Ref.~\cite{Wilson:1973jj} for a comprehensive review of the early developments).  Polchinski recast it as an exact functional differential equation for the interacting part of the action and used it to prove the perturbative renormalizability of $\phi^4$ theory~\cite{Polchinski:1983gv}.  Along with the Wegner--Houghton equation~\cite{Wegner:1972ih} and the flow equation for the one-particle-irreducible (1PI) effective action with an infrared cutoff~\cite{Wetterich:1992yh,Morris:1993qb,Bonini:1992vh}, it is the basis of the exact, or functional, RG (see Refs.~\cite{Bagnuls:2000ae,Polonyi:2001se,Rosten:2010vm,Dupuis:2020fhh} for reviews).

Even if one zeroes out all irrelevant couplings at some initial scale, the exact RG will generate an infinite number of couplings.  Thus, its relation to the standard RG of the renormalizable interactions alone has received sustained attention.  Hughes and Liu identified $\beta$-functions with the flow of the relevant couplings once the irrelevant couplings have converged onto the surface parametrized by the relevant ones, and obtained the one-loop $\beta$-function of $\phi^4$ theory from Polchinski's equation for a general smooth cutoff, with the irrelevant couplings nonzero~\cite{Hughes:1987rf} (see also Refs.~\cite{Oak:2017trw,Helias:2020cwk}).  This relation between the Gell-Mann--Low $\beta$-function and the flow of the relevant couplings was extended beyond one loop in Refs.~\cite{Bonini:1996bk,Pernici:1998tp}, the two-loop $\beta$-function was also obtained from the flow of the 1PI effective action in Ref.~\cite{Kopietz:2000bh}, and the one- and two-loop results were shown to hold for a general class of exact RG equations in Refs.~\cite{Arnone:2002yh,Arnone:2003pa}.  Sonoda recovered the conventional RG equations, with a $\beta$-function that depends on the quartic coupling alone, by describing solutions of the exact RG in terms of just a running mass and quartic coupling~\cite{Sonoda:2003um,Sonoda:2006rr,Sonoda:2006ai}.  The irrelevant couplings are determined by these two parameters, but do not vanish.  More recently, the exact RG has been reformulated to follow only the {\it essential}  couplings, those that cannot be removed by field redefinition~\cite{Baldazzi:2021ydj}, and the Polchinski flow has been proven equivalent to Connes--Kreimer renormalization~\cite{Bruned:2026bcz}.  

In the perturbative treatments above, the irrelevant couplings stay nonzero and are solved for along the flow.  The $\beta$-function is also known to give the change in the quartic coupling of a local bare action that keeps low-energy physics fixed, up to power corrections, as the cutoff is lowered~\cite{Bonini:1996bk} (see also Ref.~\cite{Sonoda:2006ai}).  There, it follows from the flow between the cutoff and low scales.  Here we instead borrow the logic of running and matching from continuum effective field theory (EFT).  After each infinitesimal step of exact running, which leaves $\lambda_4$ unchanged, we match onto a theory that contains only the renormalizable coupling, and the matching supplies the entire one-loop shift.  Each matching step moves between solutions of Polchinski's equation that are distinct, but physically equivalent up to power corrections.  Moving between equivalent trajectories has a precedent in Ref.~\cite{Sonoda:2003um}, where a field rescaling restores normalization conditions on the two-point vertex.  There, the six-point vertex survives and supplies the one-loop $\beta$-function when two of its legs are joined in a loop, while here it is removed by matching.  Wick-ordered forms of the exact RG also include this loop in the quartic coupling, but they do so by rewriting the same action, rather than by matching onto a new one.  The six-point vertex therefore remains nonzero~\cite{Wieczerkowski:1996sc,Wieczerkowski:1996ep,Chauve:2000zf}.  With the sawtooth, the exact RG reproduces the Gell-Mann--Low $\beta$-function from a single infinitesimal step, in the form used in practice, with a single running coupling and no irrelevant operators.

\section{Running and matching}

Our starting point will be the Polchinski exact RG equation, given in Euclidean space \cite{Polchinski:1983gv} (we weight the path integral by $e^{-S}$, so our $S_{\rm int}$ has an opposite sign from Ref.~\cite{Polchinski:1983gv}):

\beqa
\Lambda \, \frac{\partial S_{\rm int}}{\partial \Lambda} &=& \frac{1}{2} \int d^4 p (2\pi)^4 (p^2 \,+\, m^2)^{-1} \Lambda \frac{\partial K(p^2/\Lambda^2)}{\partial \Lambda} \nonumber \\
&& \times \left[ \frac{\partial S_{\rm int}}{\partial \phi(-p)} \frac{\partial S_{\rm int}}{\partial \phi(p)} - \frac{\partial^2 S_{\rm int}}{\partial \phi(p) \partial \phi(-p)} \right],
\label{eqn:pol}
\eeqa

\noindent where $K(p^2/\Lambda^2)$ is the smooth cutoff function whose inverse multiplies the 
quadratic term.  
For our purposes, however, we can treat $K$ as being arbitrarily close to a step function.  
Thus, its derivative can be approximated as a $\delta$-function.  We now specialize to the case of a scalar field theory with $\mathbb{Z}_2$ symmetry.  We see from Eq.~\ref{eqn:pol} that a generic operator, $\phi^n$, gets renormalized in two separate ways.  The $(\frac{\partial S_{\rm int}}{\partial \phi})^2$ term comes from tree-level
contributions with pairs of vertices $\phi^j$ and $\phi^{n+2-j}$, while $(\frac{\partial^2 S_{\rm int}}{\partial \phi^2})$ gives the one-loop contribution from $\phi^{n+2}$.  

As it is exact, Polchinski's equation will contain all operators in the theory, relevant and irrelevant.  We wish to make contact
with the standard approach to the RG, where $n$-point functions are held fixed as only relevant and marginal couplings are changed.  By a combination of running with the Polchinski equation and matching $n$-point functions onto theories with zero irrelevant couplings, one can do just that.  Our main result is a derivation of the usual one-loop $\beta$-function for the $\phi^4$ coupling starting from the exact RG of Eq.~\ref{eqn:pol}.

All external momenta, along with $m$, are considered much smaller than the cutoff.  We will always work to leading power in $p/\Lambda$.  This gives the following exact $\beta$-functions for the leading operators ($\lambda_n$ is always dimensionless, {\it e.g.}~the sextic interaction, $g_6\phi^6/6! = \lambda_6 \phi^6/(6! \Lambda^2)$):
\beqa
\beta_4 &=& -\frac{\lambda_6}{16 \pi^2} \\
\beta_6 &=& 2\lambda_6 \,+\, 6! \, \frac{\lambda_4^2}{72} \, \Lambda \, \delta(|p_1 + p_2 + p_3| - \Lambda)
\,-\, \frac{\lambda_8}{16 \pi^2}
\eeqa

\noindent  The nonstandard form of $\beta_6$ comes from its origin as the tree-level contribution to running.
Only propagators at the cutoff cause running in the Polchinski RG.  The 1-d $\delta$-function restricts to only 
those external fields whose momentum adds up to $\Lambda$.  There is, of course, an infinite tower of such operators.  However,
if we start at a particular $\Lambda_0$ with zero irrelevant couplings, the only irrelevant coupling generated by running down an infinitesimal distance
is $\lambda_6$ (the mass also shifts, which we absorb into $m^2$).  Thus, it is consistent to ignore all higher point interactions.  Furthermore, $\lambda_6$ itself won't contribute to any running at leading order in the infinitesimal, $i.e. \; \lambda_4(\Lambda_0) \,=\, \lambda_4(\Lambda_0-d\Lambda) \, \equiv \, \lambda_4$.

Integrating the nontrivial $\beta_6$ equation with $\lambda_{6,8}(\Lambda_0) = 0$, we get the following expression for $\lambda_6(\Lambda)$ to leading order in $d\Lambda$:
\beq
\lambda_6 (\Lambda) \,=\, 6! \, \frac{\lambda_4^2}{72} \, (\theta(\Lambda - |p_1 + p_2 + p_3|) \,-\, \theta(\Lambda_0 - |p_1 + p_2 + p_3|))
\eeq

\begin{figure}
\centering
\includegraphics[width=0.9\textwidth]{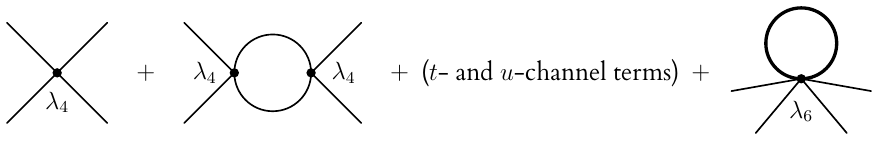}
\caption{Contributions to the four-point function at cutoff $\Lambda_0 - d\Lambda$.  The loop from the sextic vertex (thick line) only contributes when the norm of the loop momentum plus two external momenta is in the shell between $\Lambda_0 - d\Lambda$ and $\Lambda_0$.}
\label{fig:fourpoint}
\end{figure}

\noindent  We can see that for the infinitesimal step we are interested in, $\lambda_6$ will only turn on for the slice of width $d\Lambda$
beneath $\Lambda_0$, where it will be negative.  We can now compute the amputated, connected four-point functions for the theory, $G^{(4)}$, defined at cutoff $\Lambda_0 - d\Lambda$ to $\mo(\lambda_4^2)$.  The contributions from the $\lambda_4$ vertex ($G^{(4)}_4$) are standard, but we will work through the calculation of that from the $\lambda_6$ vertex ($G^{(4)}_6$).  The graph that contributes to $G^{(4)}_6$ is a single six-point vertex with two legs joined up into a loop, the last graph in Figure \ref{fig:fourpoint}.
Perhaps the trickiest part of the calculation is getting the contraction combinatorics correct.  Schematically, writing the four-point function as a scattering amplitude with all momenta incoming and a single insertion of the sextic interaction, we have
\beq
\frac{\lambda_4^2}{72 \, \Lambda_0^2} \langle 0 | \overline{\phi_1 \phi_2 \phi_3} \, \phi_4 \phi_5 \phi_6 | \phi_a \phi_b \phi_c \phi_d \rangle,
\eeq

\noindent where $\phi_{a,b,c,d}$ are the external fields and the barred fields are those whose momenta are in the $\theta$-function.  Our assumption has been that the external fields' momenta are well beneath the cutoff.  Thus, any contraction of three external fields into the barred fields must vanish.  Put another way, the internal contraction for the loop must connect a barred to an unbarred field.  This gives 216 contractions, 9 for the loop times 24 for the external fields.  The cutoff restricts the loop integral further.  Let $q$ be the momentum in the $\theta$-functions, which must lie in the slice, and $k$ the sum of the two external momenta that enter with it, so that the loop line carries $q - k$.  In the theory with cutoff $\Lambda_0 - d\Lambda$ and $d\Lambda \ll |k| \ll \Lambda_0$, we need $|q - k| \simeq |q| - \hat{q}\cdot k < \Lambda_0 - d\Lambda$, while $|q| > \Lambda_0 - d\Lambda$ in order to trip the $\theta$-function to give a nonzero value.  These conditions hold when $\hat{q}\cdot k > 0$ and fail when $\hat{q}\cdot k < 0$, so only half of the loop momentum shell contributes.\footnote{Such dependence on the angles between momenta is characteristic of a sharp cutoff~\cite{Morris:1993qb,Morris:1995af}, but the result is not.  For a smooth cutoff function $K$ and zero external momentum, the matching loop contains $K\,\partial_\Lambda K = \frac{1}{2}\,\partial_\Lambda K^2$, which again gives 1/2.  The counterpart for running along a single trajectory, $(K-1)\,\partial_\Lambda K = \frac{1}{2}\,\partial_\Lambda (K-1)^2$, appears in Ref.~\cite{Hughes:1987rf}.}  The 216 contractions thus come with a factor of 1/2, and we now just need to do a loop integral made especially easy by the $\theta$-functions:
\beqa
G^{(4)}_6 &=& \frac{\lambda_4^2}{72 \, \Lambda_0^2} \, \frac{216}{2} \int_{\Lambda_0 - d\Lambda}^{\Lambda_0} \frac{d^4q}{(2\pi)^4} \frac{1}{q^2+m^2} \nonumber \\
	&=& \frac{3 \lambda_4^2}{2 \Lambda_0^2} \frac{\Lambda_0 d\Lambda}{8 \pi^2},
\eeqa 
up to terms of $\mo(|k|/\Lambda_0)$.  Corrections linear in the momentum are specific to a sharp cutoff~\cite{Morris:1993qb}; for a smooth one, the corrections begin at $\mo(k^2/\Lambda_0^2)$.  As mentioned before, $G^{(4)}_4$ takes its standard form, up to cutoff-independent terms proportional to $\lambda_4^2$,
\beq
G^{(4)}_4 = - \lambda_4 \,+\, \frac{\lambda_4^2}{32\pi^2} \int_0^1 dx \log\left( \frac{(\Lambda_0 - d\Lambda)^2}{m^2+x(1-x)s} \right) \,+\, (t\ \mathrm{and}\ u\ \mathrm{terms}),
\eeq
\noindent where $s = (p_1 + p_2)^2$ is Euclidean, and likewise for $t$ and $u$.  We want to match to a theory such that $G^{(4)} \,=\, G^{(4)}_4 \,+\, G^{(4)}_6 \,=\, G^{(4)'}_4$, $i.e.$, we get the same
four-point function up to $\mo(p/\Lambda_0)$, but with zero irrelevant couplings.  We know a theory exists with (almost) the same IR physics from
Polchinski's result that irrelevant couplings all flow to values fixed by the relevant couplings, up to $\mo(\Lambda^2/\Lambda_0^2)$, as the cutoff $\Lambda$ is lowered.  In principle, we could integrate
the entire batch of exact RG equations from our starting point at $\Lambda_0$ down to some IR scale, and then change to a trajectory with nearly identical
values for irrelevant couplings.  Integrating this all the way up to $\Lambda_0 - d\Lambda$, we could then get $\lambda_4$ for the theory with zero irrelevant couplings.  This seems prohibitively difficult, and thus matching with a high-scale cutoff, but with soft external fields, seems much simpler.  We call this procedure of running an infinitesimal distance followed by matching down to the $\lambda_4$-axis the ``sawtooth.''

\begin{figure}
\centering
\includegraphics[width=0.75\textwidth]{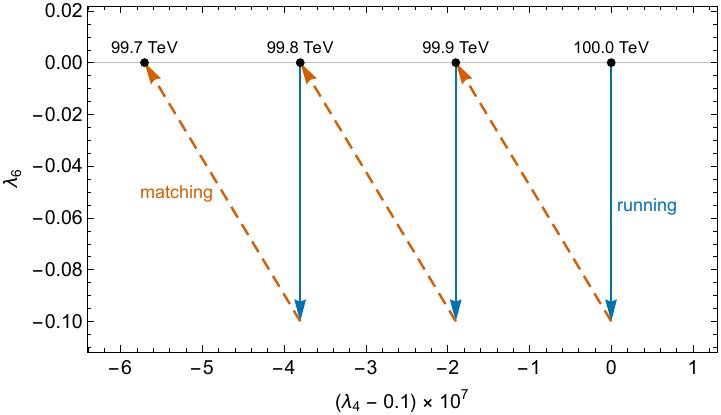}
\caption{Three sawtooth steps in the $\lambda_4$-$\lambda_6$ plane, starting from $\lambda_4 = 0.1$ at $\Lambda_0 = 100$ TeV with $d\Lambda = 100$ GeV.  Solid arrows show running with the Polchinski equation and dashed arrows show matching.  For $\lambda_6$, we take $|p_1 + p_2 + p_3|$ to lie in the slice just integrated out, so that the $\theta$-functions in Table \ref{tbl:couplings} give $-1$.}
\label{fig:sawtooth}
\end{figure}

If we add a term to $\lambda_4$ proportional to $\lambda_4^2$, it won't modify the one-loop contribution to $G^{(4)}_4$ except at higher order.  Thus, for the purposes of this matching, we can ignore it.  We get
\beq
G^{(4)} = - \left( \lambda_4 \,-\, \frac{3 \lambda_4^2}{2 \Lambda_0} \frac{d\Lambda}{8 \pi^2} \right) \,+\, \left( 
\lambda_4^2 \;\; \textrm{one-loop}\right).
\eeq
\noindent From this, we can set $\lambda_4'(\Lambda_0 - d\Lambda)$ in the new theory,
\beq
\lambda_4'(\Lambda_0 - d\Lambda) \,=\, \lambda_4(\Lambda_0) \,-\, \frac{3\lambda_4(\Lambda_0)^2 \, d\Lambda}{16 \pi^2 \Lambda_0},
\eeq
\noindent and at last, 
\beq
\beta_{4 \, \mathrm{sawtooth}} \,=\, \frac{3\lambda_4^2}{16\pi^2}.
\eeq
This procedure can be iterated as we once again have a theory with zero irrelevant couplings.  Thus, as long as it is legitimate to neglect $\mo(p/\Lambda_0)$ corrections, we can run down $\lambda_4$ using $\beta_{4 \, \mathrm{sawtooth}}$.\footnote{With no irrelevant interactions, $\lambda_4$ is the only dimensionless coupling, and we may trade the hard cutoff for a continuum regulator, such as dimensional regularization, where loop momenta run to infinity.  Up to power corrections, and identifying the renormalization scale $\mu$ with $\Lambda$, the couplings in the two schemes are related by a finite redefinition $\lambda_4 \to \lambda_4 + c \lambda_4^2 + \mo(\lambda_4^3)$, with $c$ independent of scale, which leaves the one-loop $\beta$-function unchanged~\cite[Sec.~7.8]{Collins:1984xc} (see Ref.~\cite{Baldazzi:2020vxk} for regulators that reproduce dimensional regularization within the exact RG).}  In Table \ref{tbl:couplings}, we show the couplings at the three points we considered.  Although the couplings change, physics stays fixed up to $\mo(p/\Lambda_0)$ corrections.  Figure \ref{fig:sawtooth} shows three such steps for $\lambda_4(\Lambda_0) = 0.1$, $\Lambda_0 = 100$ TeV, and $d\Lambda = 100$ GeV.
\begin{table}
\centering
\begin{tabular}{| l | c | c | c |}
\hline
   & $\Lambda_0$ & $\Lambda_0 -d\Lambda$ running & $\Lambda_0 - d\Lambda$ matching \\ \hline
  $\lambda_4$ & $\lambda_4(\Lambda_0)$ & $\lambda_4(\Lambda_0)$ & $\lambda_4(\Lambda_0) \,-\, \frac{3\lambda_4(\Lambda_0)^2 \, d\Lambda}{16 \pi^2 \Lambda_0}$ \\ \hline
  $\lambda_6$ & 0 & $6! \, \frac{\lambda_4^2}{72} \, [\, \theta(\Lambda_0 -d\Lambda - |p_1 + p_2 + p_3|) $ & 0 \\ 
  &  & $-\,\theta(\Lambda_0 - |p_1 + p_2 + p_3|)]$ & \\ \hline 
\end{tabular}
\caption{Couplings in a sawtooth renormalization step of $\phi^4$ theory.}
\label{tbl:couplings}
\end{table}

\section{Outlook}

Given how simply the sawtooth converts an exact RG result to a continuum one at one loop, it is interesting to consider how one might extend this approach to other theories and to higher orders.  Firstly, a worthwhile extension would be to recover the scheme-independent two-loop $\beta$-function coefficient, where the matching involves momentum-dependent operators and wavefunction renormalization.  Secondly, one could treat gauge theories, as exact RG equations that maintain gauge invariance have been constructed for both pure Yang-Mills~\cite{Arnone:2006ie} and QCD~\cite{Morris:2006in}.  Thirdly, Ref.~\cite{Baldazzi:2021ydj} removes certain couplings, deemed ``inessential,'' by field redefinitions, which one might relate to the matching step used here.  Lastly, the holographic Wilsonian RG closely parallels Polchinski's equation, with multi-trace operators generated along the flow even if initially absent, like $\lambda_6$ here~\cite{Heemskerk:2010hk,Faulkner:2010jy} (see Ref.~\cite{Fan:2011wm} for holographic anomalous dimensions of single- and double-trace operators).  By contrast, the couplings in the Hamilton--Jacobi form of the holographic RG~\cite{deBoer:1999tgo} correspond to single-trace operators alone, as discussed in Ref.~\cite{Heemskerk:2010hk}, and the quantum RG trades the multi-trace operators generated at each step for fluctuating single-trace sources~\cite{Lee:2013dln}.  The Wilsonian and Hamilton--Jacobi descriptions have been related in Refs.~\cite{Balasubramanian:2012hb,Lizana:2015hqb}.  It would be interesting to see whether a large-$N$ sawtooth, with multi-trace operators of sufficiently high dimension removed by matching, offers a simpler route between them.

We have seen how the standard, computationally practical approach to quantum field theory follows from the exact RG.  Similar EFT-inspired methods may prove useful for simplifying other formal approaches.

\begin{acknowledgments}
MB thanks the Institute for Advanced Study and the Yukawa Institute for Theoretical Physics where portions of this work were done.  MB also thanks Nima Arkani-Hamed for conjecturing that a sawtooth RG would recover the standard $\beta$-function and Clifford \mbox{Cheung}, A.~Liam Fitzpatrick, and Jared Kaplan for useful discussions.  MB appreciates Jared Kaplan's efforts toward developing Claude, which was useful for finding and summarizing many of the  references. 
\end{acknowledgments}

\bibliographystyle{JHEP}
\bibliography{sawtoothRG}

\end{document}